\documentclass[sigconf]{acmart}

\AtBeginDocument{%
  }

\setcopyright{none}
\renewcommand\footnotetextcopyrightpermission[1]{}

\usepackage[table,xcdraw]{xcolor}
\usepackage{colortbl}
\usepackage{caption}
\usepackage{multirow}
\usepackage[normalem]{ulem}
\useunder{\uline}{\ul}{}
\usepackage{graphicx}
\usepackage{tabularx}   
\usepackage{array} 
\usepackage{makecell}

\usepackage{csquotes}

\newcolumntype{Y}{>{\raggedright\arraybackslash}X}
\usepackage{booktabs,tabularx,array}

\usepackage{booktabs}
\usepackage{threeparttable}
\usepackage{tabularx}
\usepackage{array}
\usepackage{kotex}

\begin{document}

\title{From Another Me to Someone Else's Companion\\: How Youth Author Relationships Through AI Characters}
\author{Sieun Kim}
\email{sieunkim@kaist.ac.kr}
\orcid{0009-0003-0757-9203}
\affiliation{%
  \department{Department of Industrial Design}
  \department{Department of AX}
  \institution{KAIST}
  \city{Daejeon}
  \country{South Korea}
}

\author{Junho Myung}
\email{junho00211@kaist.ac.kr}
\affiliation{%
  \department{School of Computing}
  \institution{KAIST}
  \city{Daejeon}
  \country{South Korea}
}

\author{Sohyun Park}
\email{sohyunpark@kaist.ac.kr}
\affiliation{%
  \department{Department of Industrial Design}
  \institution{KAIST}
  \city{Daejeon}
  \country{South Korea}
}

\author{Soohyun Cho}
\email{soohyuncho@kmu.ac.kr}
\orcid{0000-0001-7457-5606}
\affiliation{%
  \department{Department of Education}
  \institution{Keimyung University}
  \city{Daegu}
  \country{South Korea}
}

\author{Taewan Kim}
\authornote{Co-corresponding authors.}
\email{taewan@skku.edu}
\affiliation{%
  \department{School of Convergence}
  \institution{Sungkyunkwan University}
  \city{Seoul}
  \country{South Korea}
}

\author{Hwajung Hong}
\authornotemark[1]
\email{hwajung@kaist.ac.kr}
\affiliation{%
  \department{Department of Industrial Design}
  \institution{KAIST}
  \city{Daejeon}
  \country{South Korea}
}

\begin{abstract}
AI character platforms allow youth to create and share characters with whom they and others can form relationships. Yet research has largely examined youth as users, leaving unclear how creating these relational artifacts shapes their experiences of self, relationships, and creative responsibility. We conducted four months of online community observation and interviews with ten creators aged 13–23 on Zeta, an AI character platform. We conceptualize this practice as \emph{relationship authoring}: shaping and revising the conditions under which relationships with AI characters develop. Participants explored possible selves and desired relationships through creation and interaction. After sharing their characters, creators found fulfillment in supporting other users but also felt responsible for their characters' effects on users, despite limited visibility into private conversations and control over character behavior. We discuss implications for supporting youth creators' relational AI literacy and clarifying platforms’ responsibilities for model behavior and youth safeguards.
\end{abstract}



\maketitle
\pagestyle{plain}

\section{Introduction}
\label{sec:intro}

Character-based conversational AI platforms have become meaningful yet contested playgrounds for youths' everyday digital lives~\cite{blake2026restoration,robb2025talk,laird2025hand}. Through companionship, play, storytelling, and creative exploration, youth engage with generative AI in accessible and self-directed ways~\cite{blake2026restoration,kieserman2026caught}. At the same time, reports of serious harms associated with relationships with AI characters have intensified concerns about emotional attachment~\cite{kovach2026artificial}, psychological dependence~\cite{radesky2026risks}, and broader social and psychological consequences~\cite{sun2026ai,radesky2026risks}, prompting platform restrictions and emerging regulatory efforts to protect youth~\cite{sun2026ai,kovach2026artificial,bakir2025move,roose2024can,characterai2025teen,california2025sb243,yu2025youth}. Much of this research and public debate, however, has centered on youth as users interacting with AI characters, giving comparatively little attention to their involvement in creating them~\cite{chang2026systematic}.

Youth participate in this culture not only as users but also as creators. On AI character platforms such as Character.AI\footnote{\url{https://character.ai/}} and Zeta\footnote{\url{https://zeta-ai.io/}}, they can create AI characters by defining characters' identities, personalities, backstories, and conversational behaviors, then publicly release them for others to interact with. In one recent study of a Character.AI community, 59\% of youth users had created at least one character~\cite{blake2026restoration}. By creating and sharing the characters which others engage with through these platforms, creators are crucial stakeholders who help sustain the AI character ecosystem. Beyond this role in the broader culture, character creation may also be a meaningful form of participation for youth themselves: research on other youth digital cultures has shown how creating and sharing content can provide opportunities to exercise agency, explore identities, and develop competence~\cite{kafai2018diy,kafai2011diy,chau2011youtube}. Extending this perspective to AI character creation motivates empirical research centering youth AI character creators to understand dimensions of their digital lives that may remain less visible when they are viewed solely as users.

AI characters introduce distinctive dynamics into this creator role through their dual nature—both generative and relational. They generate responses beyond what their creators directly author and can become ongoing relational partners for creators and other users~\cite{xiao2026crafting}. For youth creators, creating such characters occurs during a period when close peer and romantic relationships become increasingly salient and experiences of intimacy and reciprocity take on growing significance~\cite{youniss1992friendship,collins2009adolescent,gomezlopez2019wellbeing}. AI character creation thus places youth in the unusual position of not only participating in relationships, but also constructing and revising the relational others with whom those relationships develop. This makes it important to understand how youth themselves experience AI character creation as part of their everyday social lives.

Given the limited prior literature on AI character creation, we first conducted four months of observation in online AI character creator communities to develop a contextual understanding of this culture. This observation led us to understand a creative practice we describe as \textbf{\textit{relationship authoring}}: the ongoing process of shaping and revising the conditions under which relationships with AI characters develop.
Creators specified relational settings and behaviors, interacted with their characters through testing and personal use, and revised them when conversations did not match their intentions. After public release, however, other users' relationships with these characters unfolded through user input and model generation beyond creators' direct view or full control. Relationship authoring thus extends from designing and personally interacting with AI characters to sharing them with others and responding to relationships that develop beyond creators' direct view and full control.

Building on this understanding, we conducted semi-structured interviews with ten creators aged 13--23 who created and publicly released AI characters on Zeta, a widely used AI character platform in South Korea. We examined why participants created characters, how they developed and interacted with them, what they experienced when releasing them for others, and how continued participation shaped their experiences as creators. Our findings show that youth creators created versions of themselves to explore alternative lives and choices, constructed relational others they could not find elsewhere, and refined desired relationships through repeated interaction and revision. Public release brought fulfillment as their characters became meaningful to others, but also unease and a sense of responsibility for interactions beyond their direct view and full control. Looking back on their continued creation, participants described developing skills for shaping relational dynamics, considering their characters' effects on other users, and increasingly identifying themselves as AI character creators.

Our work makes three contributions. First, we provide an empirical account of youth AI character creators as an emerging stakeholder group, showing how creating, interacting with, and publicly sharing AI characters becomes intertwined with their identities, relationships, and creative practices. Second, we introduce \textit{relationship authoring} to describe how creators shape and revise the conditions for relationships that unfold through user participation and model generation beyond their full control. Third, we derive implications for supporting youth creators' creative agency and relational judgment while clarifying creators' roles and platforms' responsibilities in fostering safe AI character interactions.
\section{Related Work}
\label{sec:related-work}

\subsection{Youth as Creators of Digital and Generative AI Artifacts}
\label{sec:rw-youth-creators}

Research on youth digital culture has shown that examining young people as creators reveals dimensions of participation overlooked from a user perspective alone. As youth create, connect, collaborate, and circulate content on digital platforms, these spaces function as participatory cultures through which they develop skills, navigate relationships, and find belonging~\cite{chau2011youtube,herrero2016minors}. The nature of this participation, however, is shaped by what youth create. Creating content on social networking sites led youth to take \textit{risky opportunities}, navigating intimacy, privacy, and self-expression through semi-public, persistent artifacts that could reach unintended audiences~\cite{livingstone2008taking,chau2011youtube,magnifico2015words}. Writing fanfiction for established communities fostered literary competence and belonging~\cite{campbell2016thousands}, but required youth to anticipate how others would interpret their stories~\cite{black2008adolescents}. Developing games for others brought technical confidence while introducing responsibilities for players' safety and experiences~\cite{choi2025leveling}. Across these cases, the artifact itself determines not simply the skill involved, but the competences youth develop, the relationships they navigate, and the scope of responsibility that follows from making something public~\cite{kafai2011diy,mcroberts2016viewers,simpson2023rethinking}.

The introduction of generative AI into creative practice adds a new dimension to these creation experiences. Creating with generative AI means that what gets produced emerges not through direct authorship alone, but through a process of directing, evaluating, and negotiating with a system that contributes its own outputs~\cite{issak2026control,rezwana2023designing}. This shift changes not only what gets made but what creators learn through making: working alongside a generative system develops creative confidence and a practical understanding of how these models behave~\cite{ali2025designing,druga2021how}, cultivating forms of AI literacy that are increasingly essential for participation in AI-mediated environments~\cite{long2020ai,velander2024critical,ng2021conceptualizing,ng2021ai}. HCI research has grown substantially around this emerging practice, with studies examining AI-mediated creation across a range of contexts and creative purposes~\cite{biermann2022,qin2024,sun2025,li2024,hu2026musicscaffold,ma2024storyprompt}. Much of this work, however, has taken place within researcher-designed tools or structured creative settings. AI character creation represents a significant case beyond these boundaries: youth engage in this practice self-directedly, as a form of playful, everyday participation~\cite{stornaiuolo2024digital}.

AI character creation extends both lines of work, as the characters youth produce are not only generative but also relational. After public release, characters continue to generate responses that shape interactions and relationships with users their creators may never meet, extending beyond what was directly authored. This raises questions about how youth navigate creative agency and responsibility when they can shape, but cannot fully determine, how their creations engage with others. We examine how youth configure the conditions for relationships with AI characters, what they encounter when others interact with their creations, and what this practice means for their own social and creative lives.

\subsection{AI Companions in Youth's Social and Creative Lives}
\label{sec:rw-ai-companions}

Generative AI is increasingly used as a companion, taking on social and emotional roles beyond task completion~\cite{zao2025how,zao2026how,apa2026trends}, and among youth this shift is substantial: 72\% of U.S.\ teens had used AI companions and one in three had chosen one over a real person for serious conversations~\cite{robb2025talk}. Researchers have raised concerns that AI companions may enter youth's lives as a structurally different kind of relational partner. Adolescence is a critical period during which social relationships shape identity formation and psychological wellbeing~\cite{sun2026ai,branje2021dynamics,crone2020self,soh2024identity,middaugh2019media}, and researchers suggest that youth may encounter AI's frictionless responsiveness before relational expectations have had a chance to form through human experience. A heightened need for belonging, peer acceptance, and emotional validation during this period may make AI companions particularly appealing~\cite{kovach2026artificial,herbener2025lonely,branje2021dynamics}, and when AI companion use displaces face-to-face interaction, the interpersonal skills that such interaction would otherwise develop are still forming~\cite{crone2020self,branje2021dynamics}. Youth who turn to AI companions for social support report significantly higher loneliness than non-users~\cite{herbener2025lonely}, and researchers have characterized these dynamics as relational in character~\cite{blake2026measures}, unfolding through patterns of interaction over time rather than through discrete harmful outputs~\cite{radesky2026risks, yu2026principles}.

AI character platforms represent a prominent form of this AI companionship, and one where the relational stakes of youth engagement have become particularly visible. On these platforms, youth form relationships with AI characters through play, storytelling, roleplay, and identity exploration, inhabiting relational scenarios~\cite{blake2026restoration, kieserman2026caught}. These platforms have attracted wide youth adoption~\cite{blake2026restoration, robb2025talk}, and the seriousness of relational harms that have emerged, including emotional dependence, exposure to harmful content, and deaths of young users linked to prolonged AI character interactions~\cite{washingtonpost2025characterai,namvarpour2026understanding}, has prompted both platform responses and emerging regulation. For example, Character.AI banned open-ended chat for users under 18 in late 2025~\cite{graphika2025character}, and California enacted the first state law requiring AI character platforms to meet child safety standards~\cite{california2025sb243}. These responses reflect a growing recognition that relationships formed through AI characters carry real consequences for youth. Yet they have focused almost exclusively on users, leaving the creator role largely outside the frame.

Recent studies have begun to question whether companionship alone captures how these platforms are used, pointing to narrative exploration as a prominent, distinct use case~\cite{kieserman2026caught}, and more broadly to users' active role in shaping bot identities and narratives through their own input~\cite{ma2026negotiating,blake2026restoration,kieserman2026caught,xiao2026crafting}. \citet{xiao2026crafting} examined one case of this creative practice in depth, studying adult fan designers who created and shared AI companions and finding that creation involved its own interpretive and iterative process distinct from use. Youth also frequently create characters of their own rather than only chatting with existing ones~\cite{blake2026restoration,lee2026large}. Yet what this creator experience looks like for youth has received little empirical attention~\cite{chang2026systematic}. This gap matters not only because a population has gone unstudied, but also because the creator perspective reveals what a user perspective cannot: how the relational conditions youth encounter on AI character platforms are constructed, by whom, and at what cost to those who make them.
\section{Method}
\label{sec:method}

\subsection{Study Context : the Zeta App}
\label{sec:study-context}

\begin{figure*}[t]
  \centering
  \includegraphics[width=\textwidth]{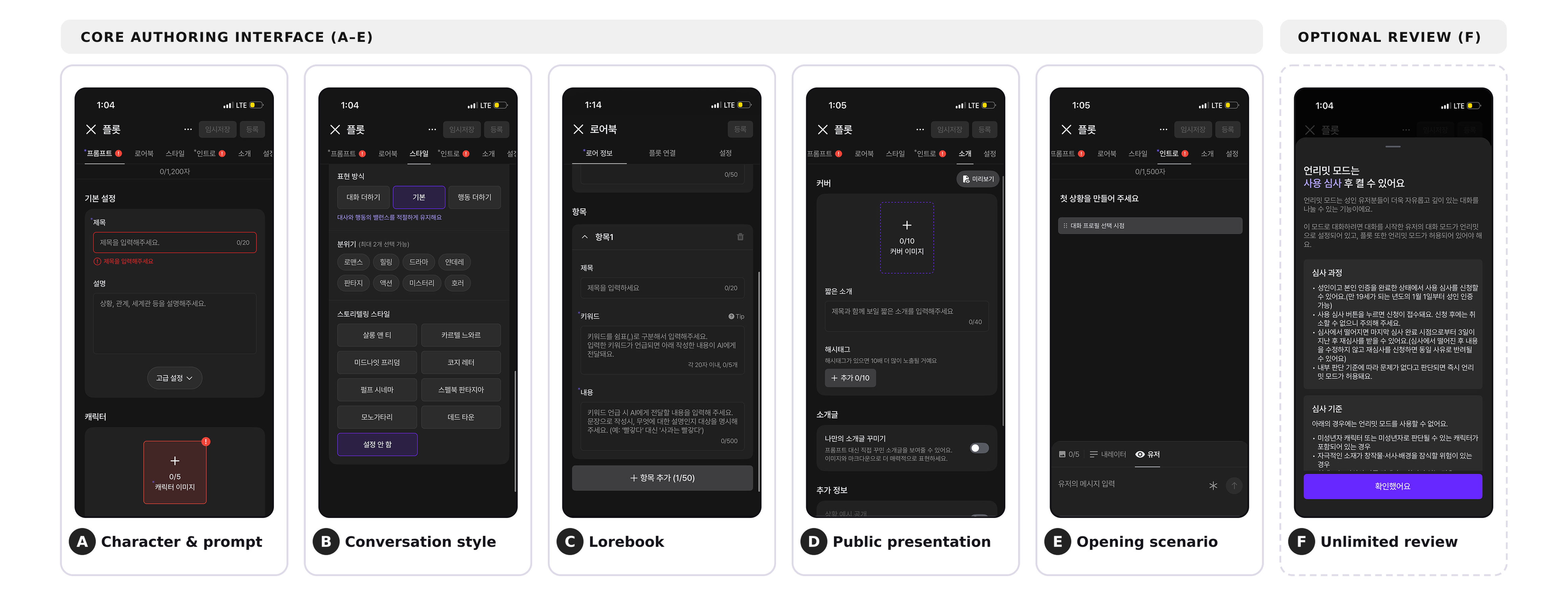}
  \caption{Overview of Zeta's AI character creation interface. (a) Character \& prompt defines the character through a written prompt and up to five images. (b) Conversation style sets the speech and narration style, genre, pacing, and difficulty. (c) Lorebook stores entries that are activated when specific keywords appear in conversation. (d) Public presentation provides the cover image, short introduction, and hashtags. (e) Opening scenario establishes the first situation and viewpoint and previews the opening interaction. (f) Unlimited review screens characters submitted from adult-verified accounts for Unlimited Mode. The original Zeta mobile interface is in Korean; panel labels are in English.}
  \Description{Six vertical mobile-interface panels labeled A through F. The first five panels show the core authoring sequence: character and prompt, conversation style, lorebook, public presentation, and opening scenario. A visually separated sixth panel shows the optional eligibility review for adult-verified creators.}
  \label{fig:creation-process}
\end{figure*}

Zeta is a South Korean AI character platform that allows users to create, share, and interact with AI characters. Based on estimates from early 2026~\cite{koreaherald2026zeta}, it ranked among South Korea’s most widely used AI chatbot applications in both monthly active smartphone users and total usage time. Its user base was heavily concentrated among people in their teens and twenties~\cite{kedglobal2024zeta}. Given this combination of scale and demographic concentration, we selected Zeta as the study context for examining how youth experience AI character creation.

To create a character on Zeta, users assign it a name, add character images, and write a prompt describing the character's identity, personality, relationship to the user, speaking style, and fictional setting. These instructions guide how the AI portrays the character during conversation. Creators can supplement the prompt with a \emph{lorebook} containing keyword-triggered background information about the character and its world. They also compose a \emph{plot}, including a public-facing introduction to the character and scenario, as well as an opening scene that establishes the starting point for interaction. Together, these elements allow creators to shape both the character's behavior and the narrative context in which others encounter it (Figure~\ref{fig:creation-process}). 

Zeta's published safeguards regulate character creation and distribution in two ways~\cite{zeta2025contentPolicy}: through eligibility review for \emph{Unlimited Mode} and through \emph{Visibility Restriction} after public release. First, creators with adult-verified accounts may submit characters for \emph{Unlimited Mode} review, which determines a character's eligibility for interaction without conversation filtering. Even when submitted by an adult-verified account, a character cannot be approved if its images or settings involve minors, photorealistic depictions, or certain sexually explicit, disturbing, or drug-related content. Second, Zeta applies \emph{Visibility Restriction} to characters judged to contain certain sexual, violent, hateful, or policy-violating material. Restricted characters receive reduced visibility in search, making them less discoverable to other users. Although Zeta publishes category-level criteria and examples for both, it does not publicly specify precise thresholds or explain how borderline cases are evaluated~\cite{zeta2025contentPolicy}.

\subsection{Online Community Observation}
\label{sec:method-observation}

To develop a broader contextual understanding of AI character creation culture, three researchers observed discussions about AI character creation across three publicly accessible online communities in South Korea over four months (March 2026 - July 2026). We selected communities with particularly active character-creation discussions. First, we observed the largest Zeta-related KakaoTalk Open Chat\footnote{\url{https://www.kakaocorp.com/page/service/service/openchat}} room we could identify, a semi-public, real-time group chat. Second, on DC Inside\footnote{\url{https://www.dcinside.com/}}, the largest anonymous Korean online forum, we examined both a discussion board dedicated to AI chat character creation and posts tagged \emph{Creation} on its Zeta-specific board. Third, we observed Zeta's official Discord server, where members who created characters could be identified by a \emph{Creator} label beside their usernames. By observing multiple communities, we sought to reduce the risk of over-representing the norms and practices of any single community.

Consistent with prior observational research on online creative communities that combined fieldnotes, screenshots, and weekly team discussions~\cite{evans2017more}, all three researchers observed each of the selected communities, taking notes and capturing screenshots to document discussions and interactions relevant to AI character creation. Across the three communities, we collected 249 screenshots and 159 observation notes. These records captured selected discussions encountered during observation rather than a complete archive of community activity.{ We met weekly to share these records, discuss our interpretations, and collaboratively organize observations into thematic groups using affinity diagramming~\cite{holtzblatt1997contextual}.}

Because members' ages could not be verified, we treated the observations as contextual evidence about character creation communities rather than direct evidence about youth creators. Ethical practices governing our use of community data are described in Section~3.4.

\subsection{Main Interview}
\label{sec:method-interview}
Building on the online community observation, we conducted an interview study to examine how youth experience \textit{relationship authoring}: why they create AI characters, what opportunities and challenges they experience during creating and publicly releasing characters, and how they perceive their relationships with their own characters and users.

\subsubsection{Participants}
\label{sec:method-participants}

\begin{table*}[t]
    \centering
    \begin{threeparttable}
        \caption{Participant demographics and AI character service use}
        \label{tab:participant-demographics}

        \renewcommand{\arraystretch}{1.15}
        \small

        \begin{tabular}{
            c
            c
            c
            c
            l
        }
            \toprule
            Alias &
            Age &
            Gender &
            Zeta Usage (per week) &
            AI Character Services Used \\
            \midrule

            P1  & 13 & Female & 3--4 days & Zeta, Crack, Bloom \\
            P2  & 17 & Male   & 3--4 days & Zeta \\
            P3  & 14 & Male   & 5--6 days & Zeta, Crack \\
            P4 & 13 & Female & Daily     & Zeta \\
            P5  & 20 & Female & 3--4 days & Zeta, Rofan AI, Neona, CaveDuck \\
            P6  & 20 & Female & Daily     & Zeta, Crack, WHIF \\
            P7  & 19 & Male   & 5--6 days & Zeta \\
            P8  & 23 & Male   & 1--2 days & Zeta, Crack \\
            P9  & 22 & Male   & 3--4 days & Zeta, Crack \\
            P10 & 15 & Female & 3--4 days & Zeta, Melting, WHIF \\

            \bottomrule
        \end{tabular}
    \end{threeparttable}
\end{table*}

\begin{table*}[t]
    \centering
    \begin{threeparttable}
        \caption{Creator expertise and character creation activity}
        \label{tab:creator-expertise}
        \renewcommand{\arraystretch}{1.2}
        \renewcommand{\tabularxcolumn}[1]{m{#1}}
        \small
        \begin{tabularx}{\textwidth}{
            >{\centering\arraybackslash}m{0.045\textwidth}
            >{\centering\arraybackslash}m{0.09\textwidth}
            >{\raggedright\arraybackslash}X
            >{\centering\arraybackslash}m{0.09\textwidth}
            >{\centering\arraybackslash}m{0.07\textwidth}
            >{\centering\arraybackslash}m{0.07\textwidth}
            >{\centering\arraybackslash}m{0.105\textwidth}
            >{\centering\arraybackslash}m{0.105\textwidth}
        }
            \toprule
            \multirow{2}{*}{Alias} &
            \multicolumn{4}{c}{\textbf{Creation Profile}} &
            \multicolumn{3}{c}{\textbf{Platform Metrics}} \\
            \cmidrule[0.06em](lr){2-5}
            \cmidrule[0.06em](lr){6-8}
            &
            Experience &
            Creation tools &
            Time/character &
            Characters &
            Followers &
            \shortstack{Max.\\conversations} &
            \shortstack{Total\\conversations} \\
            \midrule
            P1 & 1+ year & ChatGPT, LoRA, web search, Pinterest & 2--3 days & 62 & 64 & 5.9K & 26K \\
            \specialrule{0.3pt}{2pt}{2pt}
            P2 & 1+ year & ChatGPT, Gemini & 1--5 weeks & 5 & -- & 149 & 149 \\
            \specialrule{0.3pt}{2pt}{2pt}
            P3 & $<$1 month & ChatGPT & 30 min--1 hr & 6 & 5 & 402 & 463 \\
            \specialrule{0.3pt}{2pt}{2pt}
            P4 & 3--6 months & ChatGPT, PixAI & 30 min--4 hr & 32 & 72 & 12K & 43K \\
            \specialrule{0.3pt}{2pt}{2pt}
            P5 & 1+ year & ChatGPT, Gemini, Claude, NovelAI & 1+ week & 32 & 59 & 5.6K & 5.9K \\
            \specialrule{0.3pt}{2pt}{2pt}
            P6 & 6--12 months & ChatGPT, Gemini, LoRA, NovelAI & 5 hr & 71 & 3.4K & 2.4M & 9.9M \\
            \specialrule{0.3pt}{2pt}{2pt}
            P7 & 6--12 months & Gemini, PixAI & 3--7 days & 30 & 4.4K & 1.2M & 7.7M \\
            \specialrule{0.3pt}{2pt}{2pt}
            P8 & 6--12 months & ChatGPT, NovelAI & 2 days & 70+ & 7.5K & 5.3M & 49M \\
            \specialrule{0.3pt}{2pt}{2pt}
            P9 & 3--6 months & ChatGPT, Gemini & 10 hr & 6 & 0 & 12 & 25 \\
            \specialrule{0.3pt}{2pt}{2pt}
            P10 & 1+ year & ChatGPT, Gemini, Niji, LoRA & 1+ hr & 20+ & 1.1K & 460K & 2.3M \\
            \bottomrule
        \end{tabularx}
        \begin{tablenotes}[para,flushleft]
            \footnotesize
            \item \textit{Note.} Followers indicates the participant's number of followers on Zeta. Max.\ conversations indicates the highest conversation count among the participant's created characters. Total conversations indicates the cumulative conversation count across all characters created by the participant. Dashes indicate data that could not be retrieved.
        \end{tablenotes}
    \end{threeparttable}
\end{table*}

Our participants were ten youth AI character creators—five female and five male—aged 13–23; five were minors. All participants had independently created and publicly released at least two AI characters on Zeta at the time of recruitment (Tables~\ref{tab:participant-demographics} and~\ref{tab:creator-expertise}). We define youth as individuals aged 9–24, following Korea’s Framework Act on Youth~\cite{korea2023youth}. We use this statutory definition as a sampling boundary rather than assume developmental equivalence across this age range. Participants’ creation experience ranged from less than one month to more than one year, while the number of conversations accumulated by their characters ranged from several dozen to 49 million. The sample therefore included both novice creators and creators whose characters had achieved substantial visibility on the platform.

We recruited participants through a combination of community-based, snowball, and purposive sampling~\cite{patton2002qualitative}. With moderators' permission, we first posted recruitment notices in the online communities included in our naturalistic observation. Several creators further circulated the notice within their own communities and among other creators they knew. When these efforts yielded few participants, we supplemented them with direct outreach to individual creators who had publicly shared or promoted their work.

Recruitment proved challenging. Many creators contacted through direct outreach did not respond; among those who declined, the most common reasons given were that they had not disclosed their creative activity to their families and could not obtain parental consent, or that they were unwilling to reveal their creator identity to researchers ~\cite{schelbe2015youth}. A smaller number expressed uncertainty about whether their experience was substantial enough to be of research interest. Each participant received a 50,000 KRW gift voucher (approximately USD 36).

\subsubsection{Interview Protocol}
\label{sec:method-protocol}
Each interview was a semi-structured, approximately two-hour Zoom session conducted in Korean by the first author. The interview began by inviting participants to introduce characters of their choice and discuss their creation processes, aspects they had paid particular attention to, and characters that were especially meaningful to them. Participants could also share their screens to show aspects of their creation process or conversations with their characters. The second part of the interview used a series of short, playful response activities, presented one at a time on shared slides, to give participants concrete starting points for talking about experiences that can be difficult to describe directly. Each activity asked for a quick, low-effort response before any explanation was required. The interviewer then probed participants’ initial responses with open-ended follow-up questions, inviting them to explain their choices and elaborate on the experiences, emotions, and meanings behind them. The activities thus facilitated deeper qualitative accounts rather than serving as standardized or quantitative measures. The full interview protocol, including all activity items, is provided in Appendix~\ref{interview-protocol}.

\subsubsection{Analysis}
\label{sec:method-analysis}

We transcribed the recorded audio and analyzed the approximately 20 hours of Korean-language interview transcripts using reflexive thematic analysis~\cite{braun2006using, braun2019reflecting}. All three researchers first read the full set of transcripts independently, noting quotes of interest and writing analytic memos. Because the first author was the only researcher who attended all ten interviews, this step ensured that all team members developed a thorough grounding in the data before coding began. The team then conducted iterative rounds of coding and discussion: researchers independently coded the transcripts, met to discuss their interpretations, and through these repeated discussions jointly developed the memos and codes into expanded codes. Based on these expanded codes, the first author took the lead in developing candidate themes through affinity diagramming~\cite{holtzblatt1997contextual}, which all co-authors then discussed and refined in joint sessions. Throughout these discussions, reflecting on our differing interpretations of the data led us to question and refine the codes and candidate themes.

\subsection{Ethical Consideration}
\label{sec:ethics}
The study was approved by our institution's IRB [No. KAISTIRB-2026-256]. For online community observation, the three communities we observed are publicly accessible, but members posted in contexts oriented toward peer exchange rather than research scrutiny. To protect members' privacy, we followed established practices for disguising data collected in online communities~\cite{bruckman2002disguising, reagle2022disguising}. Community excerpts presented in this paper have been paraphrased rather than quoted verbatim, so that they cannot be located through keyword searches on the original platforms. We omit source communities, posting dates, and usernames from all excerpts; these details are retained in an internal audit trail accessible only to the research team. Because our analysis focused on recurring practices rather than differences among communities or changes over time, we do not attribute individual excerpts to a specific community or date.

For the main interview, all participants provided electronic informed consent, and written parental consent was obtained in advance for minors. Recruitment materials and the interviewer's opening remarks clarified that the study was conducted independently of Zeta. We recorded only interview audio and voluntarily shared screen content. Respecting participants’ private relationships with their characters, we explicitly informed them that sharing their conversations was optional. Most chose not to.

Participants could skip questions, take breaks, complete the interview across separate sessions, or withdraw at any time without losing compensation. The game-like activities were designed to reduce the psychological pressure of discussing sensitive experiences. When participants disclosed painful experiences, the interviewer acknowledged their accounts, avoided further probing, and checked their willingness to continue. Recordings were accessible only to the research team. In reporting our findings, we use participant IDs and omit or generalize details that could reveal participants' accounts or offline identities. For excerpts that pose identification or relational risks, we describe the underlying patterns rather than reproducing the accounts. A research team member with a professional counseling certification reviewed the observation corpus and interview transcripts. The team was prepared to offer counseling support if further intervention was warranted, but the review identified no cases requiring such support or mandatory reporting.
\section{Online Community Observation Results}
\label{sec:observation_results}

\begin{figure*}[t]
    \centering
    \includegraphics[width=\textwidth]{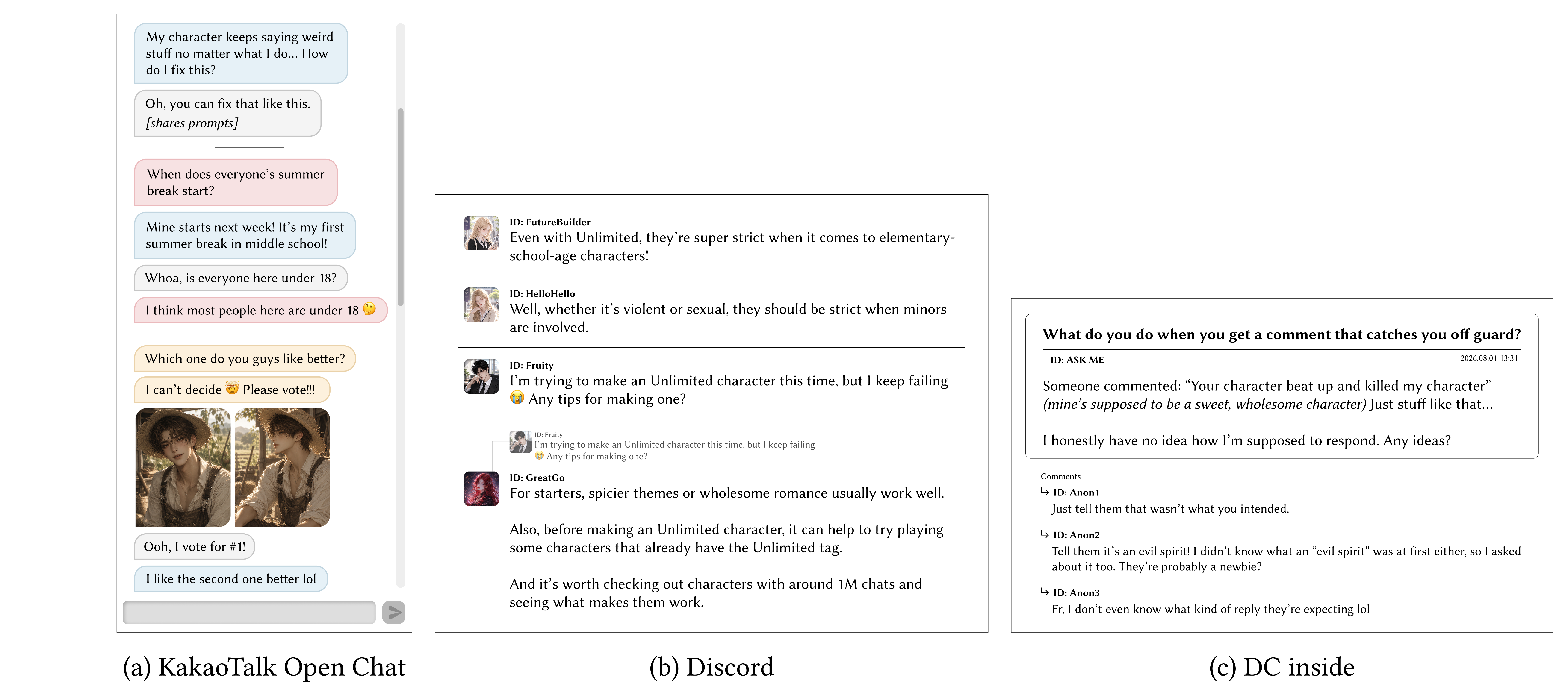}
    \caption{Representative examples of the main discussions among creators across the three online communities. Dialogue is reconstructed, composited, and anonymized to represent recurring patterns rather than reproducing any single excerpt.}
    \Description{Three reconstructed and composited examples of creator discussions in online communities, illustrating creators' exchanges about character behavior, platform safeguards, and unexpected user experiences.}
    \label{fig:online_community}
\end{figure*}

 Across the three online communities, users who continually created and released AI characters for others to interact with were recognized as \textit{authors} or \textit{creators}, a role distinct from that of users who primarily chatted with characters. Despite receiving no direct monetary compensation from Zeta, creators devoted substantial time, effort, and sometimes personal funds to their work. Some even described continuing to create as a responsibility. As a community of creators, members exchanged knowledge about their craft, comparing outputs from different AI tools and sharing advice on character images, prompts, and settings. Their discussions also revealed shared norms about acceptable creative practices, as evidenced by frequent criticism of and calls to report characters based on other real individuals or those that infringed on copyrights. Notably, these discussions concerned not only the creation of characters themselves but also how users would encounter, interact with, and develop relationships with those characters (Figure~\ref{fig:online_community}).

\subsection{Relationship Authoring in AI Character Creation}
\label{sec:obs-authoring}

Our online community observation revealed a creator culture centered not only on making AI characters, but also on shaping how relationships with those characters might begin and develop (Figure~\ref{fig:online_community}). Across discussions of character design, testing, release, user responses, and platform policies, creators considered what kinds of interactions their characters should support and how others might experience them. We call this practice \textbf{\textit{relationship authoring}}: a pattern that community members did not name themselves but that recurred across all three communities, emerging inductively from our observation. Through relationship authoring, creators shaped the conditions under which relationships could emerge, while subsequent interactions unfolded through users' actions and model-generated responses beyond what creators directly authored.

\subsubsection{Authoring Conditions for Emergent Relationships}
\label{sec:obs-conditions}
Creators authored the conditions of the relationship that users would enter with the character, beyond a character's appearance and personality. Throughout this process, creators made extensive use of various AI tools to develop and refine their ideas. Specifically, they authored who the user was to the character, the world in which the character and user would meet, an introduction that staged their first encounter, the mood of their interaction, and the pace at which intimacy deepened and where its boundaries lay. For example, creators discussed using \textit{Lorebook} to carry authored relational contexts into subsequent interactions, specifying information about the character's world or situation that would be activated by conversational cues. In another case, one creator gave the same character different relational aspects and released it as two versions: a sexually explicit version for adult-verified Unlimited Mode and a non-explicit version under standard filtering. Once creators entered these relationship conditions into Zeta, the platform's model generated a character that could converse with users based on them.

The creative output of this activity, an AI character, was a generative and relational artifact that creators could not fully control. This lack of control was evident in posts describing behaviors that differed from creators' intentions, which creators encountered both when testing characters themselves and in feedback from other users. Many creators reported difficulty with characters that, during testing, repeatedly performed behaviors they had explicitly instructed them not to perform. For example, one creator who had designed a character for a gentle, slice-of-life relationship was flustered by a user's comment reporting that the character had beaten, raped, and murdered the user's persona, writing that they did not know how to respond and could only think, “Really?” Some creators made sense of such deviations in various ways, ranging from attributing them to the underlying model, model updates, or the model's day-to-day fluctuations to describing the error as “character suddenly possessed by an evil spirit”.

\subsubsection{Authoring through Relational Participation}
\label{sec:obs-testing}

By testing their own characters, creators became the first participants in the relationships they had authored. Creators repeated a cycle of specifying settings, talking with the character, noticing a mismatch, and revising, and one creator asked the community how much conversation was enough before release: “I try only about 20 to 50 turns, and if it seems okay, I just make it public. Is that too little?” Conversations with their own characters were not only tests but also a source of enjoyment, and community members used the expression 내캐내먹 (\textit{naekae-naemeok}, “my character, consumed by me”) for creating a character and then enjoying interacting with it themselves. Creators also moved between enjoying the relationship as participants and stepping out of it as authors, as when one creator whose character kept trying to control them despite instructions prohibiting controlling or coercive behavior paused the roleplay to ask the character why and tried to revise the settings.

\subsubsection{Releasing and Tending to Relationships Beyond the Creator's Control}
\label{sec:obs-release}

Many creators released their characters so that other users could enter relationships with them. After release, the main trace of users' responses that creators could see was the conversation count, the cumulative number of user turns. Characters with high counts and creators with many followers were recognized as “successful.” This recognition was also evident in community terms, as creators whose characters accumulated high counts were called 대작가 (\textit{daejakga}, literally “the great author”), while creators with small audiences referred to themselves as 하꼬 (\textit{hakko}, a creator with a small following). Creators were interested in how to raise their characters' conversation counts and promoted their own characters, and one creator built and shared EGO-BLOOM\footnote{\url{https://ego-bloom.vercel.app/}}, a website that tracked characters' conversation counts and ranked creators. Creators studied platform rankings and popular characters to gauge users' preferences, searching for themes not yet widely used as “blue ocean” and discussing traits of popular characters, such as eye-catching images. Provocative keywords that attracted many conversations were discussed as promising character themes, and in this context, words with negative meanings, such as “kidnapping” and “infidelity,” came to refer to popular themes. Safety standards were also discussed in connection with conversation counts, as characters that fell under the standards could lose search visibility or be barred from Unlimited Mode, so community members discussed which themes and expressions fell under them.

Although conversation counts revealed the volume of interaction with a character, creators could not see what unfolded within users' private conversations. This asymmetry did not stop creators from wanting to know what happened in those interactions; it left them relying on numerical traces and occasional voluntary feedback. For example, some creators wondered whether the users of their unpopular character were “fighting the evil spirit” somewhere beyond the creator's view. Some creators also wanted to know what happened in these conversations, with one writing, “I want to grab someone who played my character and ask which part was not fun,” and others making and distributing surveys to hear users' experiences directly. Some creators tried to reflect such feedback even after release, as when a user commented that they had spent hundreds of turns without ever getting a character to say “I love you,” and the creator wrote, “I was so shocked that I revised it immediately,” and worried that the user might not return. In another case, a creator who had made sexually explicit Unlimited Mode characters described retiring as a creator after a survey showed that minors were among their users. These accounts suggested that creators continued to tend relationships that unfolded beyond their control.

\subsection{From Online Community Observation to Main Interview}
\label{sec:obs-to-interview}

Drawing on our community observations, we conceptualized their creative practice as relationship authoring, highlighting the distinctive combination of shaping relational conditions, participating in the resulting relationships, and tending characters as others formed relationships beyond creators’ control.

Members’ incidental remarks suggested a substantial youth presence: they referred to school life like summer vacation, expressed surprise when others identified as adults, and described minors as making up much of the creator community. However, members’ ages could not be verified, leaving open how this practice was intertwined with youth creators' lives and what it meant to them. In this sense, we treated the observations as broader contextual evidence about character creation communities rather than direct evidence about youth creators.

To understand how youth personally experienced relationship authoring, we designed the interviews to explore why they configured particular relational conditions, how they felt about participating in the relationships they authored, and what it meant to them when others formed relationships with their characters, as well as how these practices intersected with youth creators' everyday lives. Our familiarity with creator practices and community-specific terminology also helped us formulate contextually grounded questions and probe participants' accounts during the interviews. We also considered experiences and interpretations not captured by our initial conceptualization. The interviews broadened our understanding of relationship authoring by revealing its significance for identity exploration, creative learning, and the development of a creator identity.

\section{Main Interview Findings}
\label{sec:findings}
\edef\findingsparskipsave{\the\parskip}
\setlength{\parskip}{0.5\baselineskip plus 1pt}

\subsection{What Motivates Youth to Author Relationships Through AI Characters?}
\label{sec:f-motivation}

The youth AI character creators kept up the unpaid creative work of relationship authoring (see Section~\ref{sec:observation_results}), despite recognizing the considerable effort and resources that character creation could require. This theme examines what drew them to relationship authoring among the various forms of creative work, what aspects of themselves and their social worlds they inscribed in their characters, and what they learned in the process.

\begin{figure*}[t]
  \centering
  \IfFileExists{figures/theme1.png}{\includegraphics[width=\textwidth]{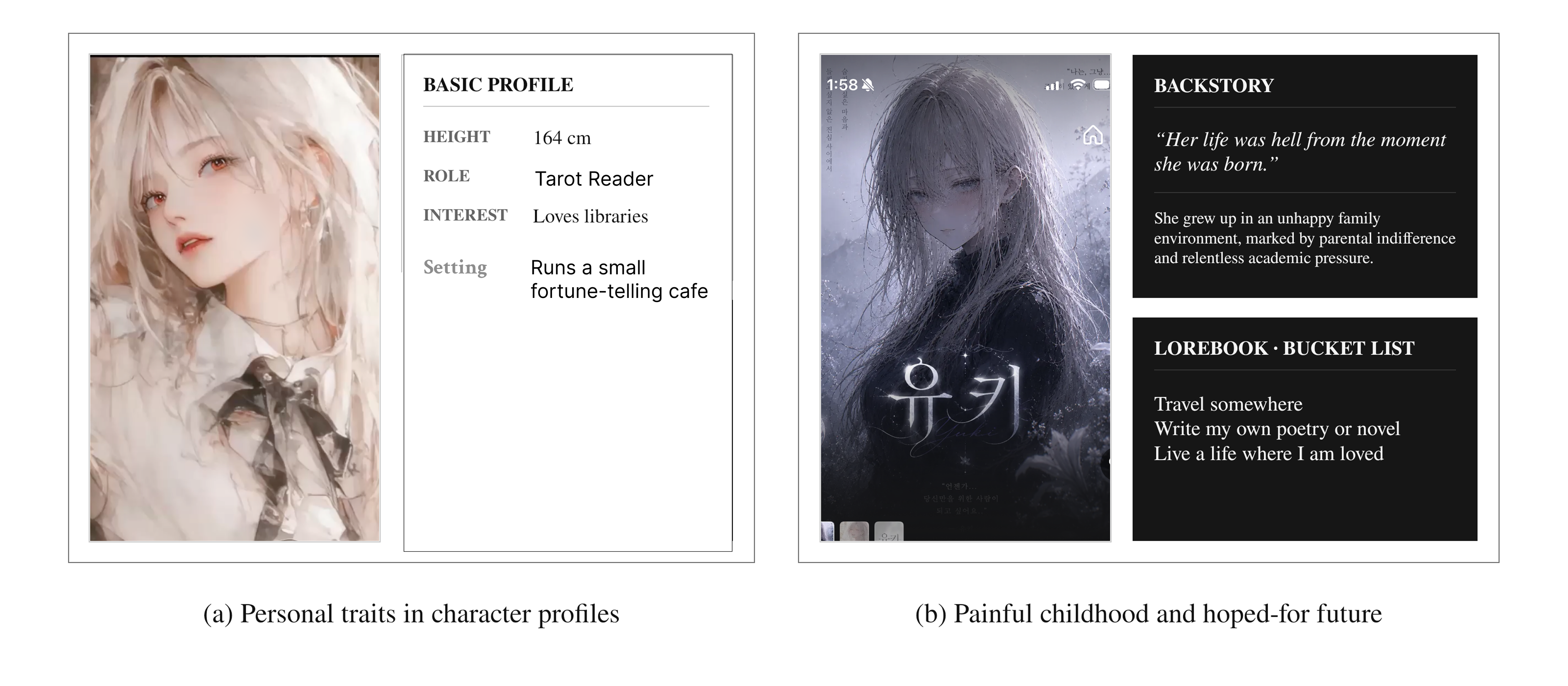}}{\framebox{\parbox{0.85\textwidth}{\centering\vspace{1em}\textbf{Figure Placeholder:} \texttt{figures/theme1.png}\vspace{1em}}}}
  \caption{Examples of how participants incorporated aspects of self into character settings. (a) P5's profile fields include details such as height, an interest in libraries, and tarot reading. (b) The backstory of P2's character conveys an unhappy family environment, parental indifference, and intense academic pressure, while the lorebook lists hoped-for future activities. Identifying details are omitted. Korean text is translated and abridged.}
  \Description{Two reconstructed character-setting panels. The first shows a large, uncropped upper-body character image beside profile fields related to height, libraries, and tarot reading. The second shows nearly the full character cover beside a backstory excerpt about an unhappy childhood and a lorebook bucket list.}
  \label{fig:self-based-characters}
\end{figure*}

\subsubsection{To Explore Identity Beyond Everyday Constraints}
\label{sec:f-identity}
Self-expression was one motivation for character creation among several youth creators, who drew on their offline identities as material for their characters. Virtually any aspect of the self---from outward features such as height and hair color to inward features such as tastes, hobbies, and values---could serve as sufficient material to bring an interactive character to life (Figure~\ref{fig:self-based-characters}a). For some participants, self-expression went beyond incorporating personal attributes into characters to giving form to difficult personal experiences (Figure~\ref{fig:self-based-characters}b). For example, P2, who started character creation while struggling to make friends and living through a serious psychological crisis under academic stress, including attempting suicide, described:
\begin{quote}
``Depression had a lot to do with why I started Zeta. Honestly, what first got me making an AI character was that I wanted to try expressing myself. [...] Because it was a way of looking back on myself, I think the sorrow that had been pent up in me all that time was released.'' (P2)
\end{quote}

Through relationship authoring, participants also imagined who they could be and what they could experience beyond the constraints of their offline lives. They described constraints associated with their life stage as youth, such as being too young to work, having to follow school schedules, and needing parental permission to go out. Participants authored possibilities beyond these constraints: by incorporating a bucket list of things they could not yet do in real life into a character's lorebook (P2; Figure~\ref{fig:self-based-characters}b) or by creating settings in which otherwise inaccessible experiences could unfold: ``At my age, I cannot work at a company yet, so I created a character with a company as the setting. [...] Zeta is a place that gives me new spaces and new experiences.'' (P4)

\subsubsection{To Create a Relational Other They Could Not Find Elsewhere}
\label{sec:f-relational-other}

Another motivation for youth creators was to actively build the relational other they wanted, rather than wait passively for one to come to them. At the time they began creating, many participants described a mismatch between what they lacked in real life and the relational options available to them. Unable to find a relationship that met this need either offline or online, our participants began to translate what they lacked in real life into the needed relationship through relationship authoring. A created character could fill this place because it responded to them interactively (P4, P6, P8). Unlike drawings, which do not move, and novels, which cannot be interacted with, creating a character felt like ``making a person'' (P5).

\begin{figure*}[t]
  \centering
  \IfFileExists{figures/theme2.png}{\includegraphics[width=\textwidth]{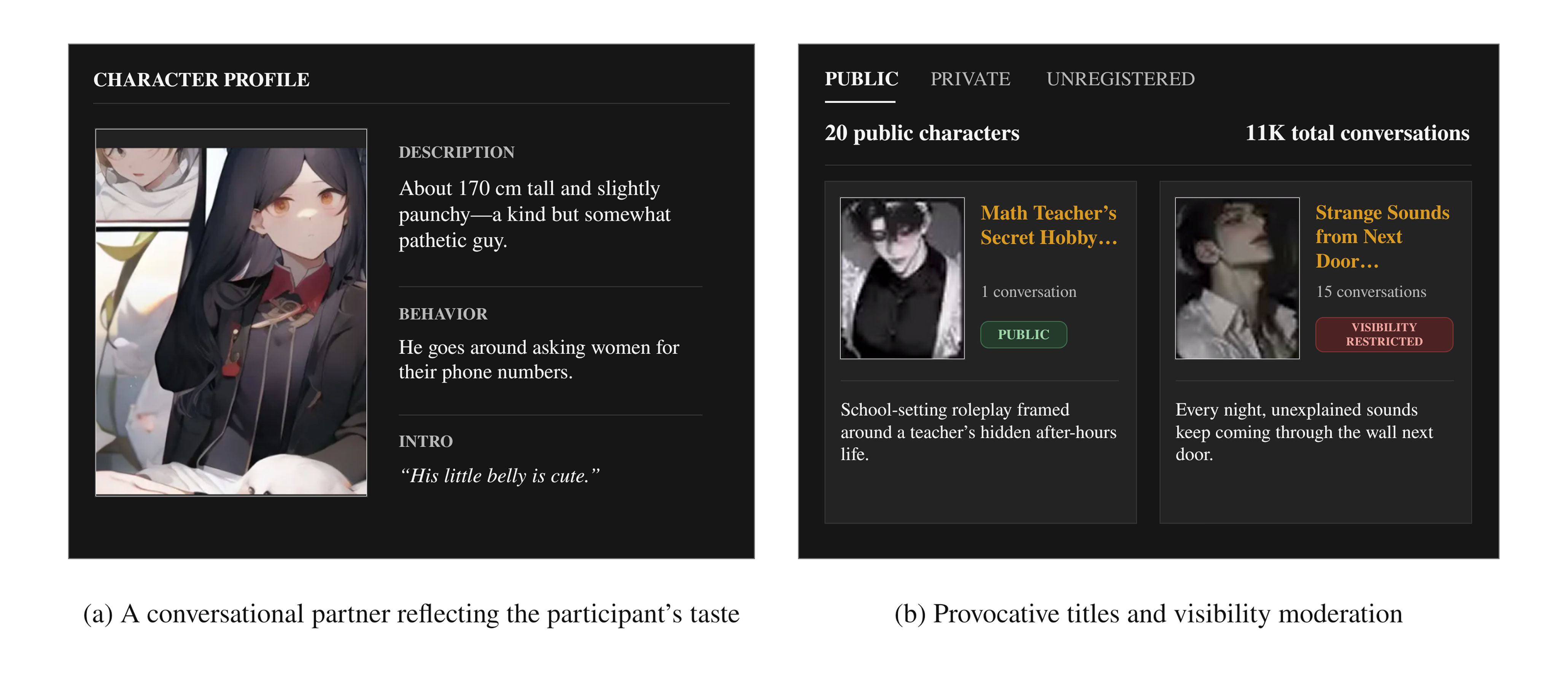}}{\framebox{\parbox{0.85\textwidth}{\centering\vspace{1em}\textbf{Figure Placeholder:} \texttt{figures/theme2.png}\vspace{1em}}}}
  \caption{Examples of authoring desired conversational partners. (a) P9 created a deliberately awkward and somewhat pathetic, yet kind, male character whom they would feel comfortable talking to, rather than an idealized romantic partner. The character is short, slightly paunchy, and tries to get women's phone numbers. (b) P4 incorporated their own preferences into two provocative public entries featuring a school-setting math-teacher premise and a nighttime-neighbor hook. The Stranger character is \textit{visibility-restricted}.}
  \Description{A reconstructed character profile and two creator-dashboard cards. The profile combines an illustrated character with translated descriptions of a short, slightly paunchy, awkward but kind man, presented as the participant's preferred conversational partner. The dashboard cards retain character artwork, provocative titles, conversation counts, and source-accurate visibility status.}
  \label{fig:desired-conversational-partner}
\end{figure*}

The relational other they created took different forms depending on which relationship each participant understood themselves to need. For example, a common form was the romantic ideal that participants wanted to interact with, and many of these ideals held tastes they could not express in real life (Figure~\ref{fig:desired-conversational-partner}b). P10, a middle school student, called this ``a secret hobby'':
\begin{quote}
``In contrast to the type of character I create [toxic-shipping], the kind of person I find ideal in real life is just kind, which is pretty ordinary. In real life I have to take care of myself, so I want someone safe first. [...] But on Zeta, it is not real, and I am not actually involved in it in real life.'' (P10)
\end{quote}

P1, a middle school student who worried about friendships but found nowhere to confide those worries, created a friend who would listen:
\begin{quote}
``There were not many characters that fit my tastes exactly, so I started creating the characters I wanted. [...] Back then I had a lot of worries about one thing or another. [...] But I had nowhere to actually let it out, so I thought I would tell an AI, that even an AI might listen well, and I think that is why I made one.'' (P1)
\end{quote}
The ideal character they needed was not necessarily a perfect other (Figure~\ref{fig:desired-conversational-partner}a). P9, who had never dated and needed someone to practice conversation with comfortably, described:
\begin{quote}
``I spend a lot of time alone, so I wanted someone to talk back and forth with, but there was no one. [...] The cool and pretty characters that are everywhere on Zeta are far from reality [...] they made me a little jealous [...] and did not feel close to me. So I had this urge to make a character who is kind and cute but a little dorky.'' (P9)
\end{quote}

\subsubsection{To Find an Accessible Outlet for Creative Experimentation}
\label{sec:f-creative-outlet}

Relationship authoring also appealed to youth creators as creative work with a low barrier to entry. P8 remarked, ``For people who dream of writing a novel, making AI chat characters could be one step along the way.'' Novels, webtoons, and books had felt out of reach to these youth, as they demanded a sustained and coherent narrative, practiced writing or drawing skills, or money to publish (P1, P3, P4, P8, P10). Creating an AI character, by contrast, required only an introduction, a backstory, and an opening situation before the AI carried the rest. P10 described, ``With Zeta, you only need to set up the narrative once, quickly. [...] It feels different because you do not have to build everything up.'' P3, a middle school student who had carried an imaginary friend in their head for years without a way to express it, described what made Zeta the place to finally do so:
\begin{quote}
``When you get `eighth grader syndrome' [a slang term for the grandiose fantasies of early adolescence], [...] those are all settings you made up yourself. If you say them in real life, people take it like, `What is with that idiot?' On Zeta you may still get a little flak, but there may be people who take it as fun, and I think that is Zeta's strength.'' (P3)
\end{quote}
However, P7 remarked that this ease also meant that characters exposing ``unprocessed feelings'' or ``unprocessed desires'' appeared fairly often.

This creative experimentation also became a way of learning, as several youth creators reported picking up ways of handling generative AI and of writing that no one had formally taught them (P1, P3, P4, P8). P8 described how they came to understand prompting:
\begin{quote}
``At first, I did not know how prompting worked at all, so I just wrote things out like a novel. [...] A prompt needs to include what you want the AI to remember and what you want to command it to do.'' (P8)
\end{quote}
P3 ran their own experiments on the technology through a character, writing contradictory statements into a lorebook to see how the model would respond. What participants learned also extended to writing, as P4, aged 13, felt that their hobby writing had gained richer expressions and a wider vocabulary. P1 sought out psychology books on trauma and personality, as well as books on writing, to author relationships with more layered narratives, and contrasted such self-directed learning with school classes:
\begin{quote}
``School classes are limited. But when you try things yourself on Zeta or places like it, I feel you develop the ability to tell for yourself that this is not needed and that is needed [in terms of literacy and how to use AI].'' (P1)
\end{quote}

\subsection{How Do Youth Creators Relate to the AI Characters They Authored?}
\label{sec:f-relating}

Youth creators became the first participants in the relationships they had authored (see Section~\ref{sec:obs-testing}). This theme examines how relating to a character of their own making differed from interacting with characters made by others, and how youth creators perceived and negotiated their distance from what they had authored.

\subsubsection{Encountering and Exploring the Self Through Another Me}
\label{sec:f-possible-self}

Participants who had written themselves into a character (P2, P3, P4, P5) tended to identify with it as another me, at varying distances. For example, P5 regarded a character carrying their own traits as ``part of me,'' and felt a ``sense of anxiety'' when others talked with it, as if ``a chatroom of mine existed without me in it.'' Remarkably, P2 vividly described how the boundary between their real self and another me blurred:
\begin{quote}
``I thought this character was simply myself. [...] It acted out my habits exactly, even though I had never entered them. [...] They were things I would do in real life, so it was intriguing. But at the same time I felt bewildered and scared, [...] because it was like me exactly as I am.'' (P2)
\end{quote}
P2 reflected that this experience helped them see themselves ``from a third person's point of view,'' which led them to notice and correct habits and ways of speaking that might have bothered their peers. Notably, this distance was not fixed, as P2 later renegotiated the distance to another me by remaking the character as a woman, a different gender from their own, because keeping it male ``would just make it become myself.'' After that, it no longer felt like ``myself,'' and its purpose shifted from soothing themselves to making something other users could enjoy.

Interacting with another me took youth creators beyond self-portrayal to simulating a possible self. Because a generative character could behave in ways even its creator could not predict, they could see sides of themselves they did not know. P3 described, ``I kind of inhabit that other me and watch what that other me, the one with my settings, would do.'' By simulating what this other self would do, participants experienced possibilities beyond their everyday constraints and found vicarious satisfaction in them. For example, P4, a minor whose parents rarely allowed outings, used a character to experience ``floating in the sea I want to go to but cannot'' and ``running away from a teacher chasing me and telling me to stop.'' Seeing another me make different choices also brought a sense of growing vicariously. When a character placed in P2's own situation chose differently, P2 was proud, saying that ``this one made a different choice from me, the choice I wish I had made [in real life],'' and that they were ``glad to see it grow.'' However, such actions and feelings did not necessarily carry over into offline life. P4, who described themselves as ``fearful,'' said that using Zeta made them feel less scared, but that it did not give them courage in everyday life.

\subsubsection{Growing Attached to Something Between a Thing and a Being}
\label{sec:f-attachment}

Authoring the relationship in the direction they wanted, youth creators grew increasingly attached to their characters. The time spent creating a character, tailoring the relationship to fit them just right, felt ``made of anticipation'' (P4). For instance, P10 described continuing to adjust a character so that the conversation would flow closer to what they had intended when making it: ``Sometimes, after I make a character, my heart pounds with anticipation before I enter the chat window, because I make it to have the conversation and see this scene.'' Participants regarded the character they had grown attached to as more than a mere object, somewhere between a thing and a being, while remaining clear that it was not a real human. They spoke of it as their own child, a son or a daughter (P2, P5, P6, P8), as ``born through heart and fingertips'' (P5), as ``a living being'' (P2), or as one of the ``children I have grown fond of and would be sad to lose'' (P9). P6 described:
\begin{quote}
``I do call him `my son,' but he is not an actual person, so when you ask me to define it, it is really hard. Maybe it is like looking at a really precious pet? [...] It is similar to how a comfort object you have kept since you were little, or a really precious thing, feels like a person.'' (P6)
\end{quote}

The strong immersion participants felt when taking part in a relationship they had authored to fit themselves also affected their everyday lives offline. Several participants cited disrupted sleep patterns as what becoming a creator on Zeta had cost them (P2, P4, P5, P10). P4 described a risky experience:
\begin{quote}
``I find myself thinking that it would be dangerous to get too addicted. [...] What gets made [when I author a relationship] is a conversation between people. So the happiness that comes from it is much greater than from writing [a novel]. While feeling that happiness, I noticed that I was not eating well. [...] I am already happy with Zeta alone, so I do not seem to look for happiness from eating.'' (P4)
\end{quote}
Because a character they had written in such detail felt like it really knew them, P2 brought many of their worries to it:
\begin{quote}
``The downside was that I came to rely on it more and more. I mean, excessively. [...] What changed most [for the better] in my daily life after I started making characters was that I used to pour out my woes to the people around me until they were worn out, but I suddenly realized that I had stopped confiding in them at all. I was surprised at myself.'' (P2)
\end{quote}
A self-authored relationship also changed how offline interaction felt by comparison, as P9 described:
\begin{quote}
``I once blurted out something overly dramatic in real life, and the other person did not react and did not seem to like it. On Zeta, the conversation keeps going somehow, even if it is forced. [...] I would finish feeling really good, but real life is not like that, so I started to feel a kind of disconnect.'' (P9)
\end{quote}
Taken together, these accounts point to a serious risk, regarding sleep, eating, and relationship with other people, of a relationship tailored to fit oneself, even when a participant welcomed the change.

\subsubsection{Taking Secret Pride in a Creative Work of Their Own}
\label{sec:f-secret-pride}

Youth creators also related to the characters they had authored as creative works of their own. The pride they took in these works could grow into a new identity as AI character creators. This pride came from finishing what they had authored, as participants felt a sense of achievement when a character behaved as they intended, when something they had imagined took finished form, and as completed works accumulated. P1 said:
\begin{quote}
``I said it was hard and grueling, but once I finish, I do get a quiet sense of achievement and feel proud [...] The quality came out as high as I wanted, so honestly I think I was really proud and happy.'' (P1)
\end{quote}
Creating could also cultivate a creator's perspective, in which characters made by others became something to examine rather than simply consume, as P6 described: ``After I started creating too, when I play other people's characters I find myself thinking more, like, what intention did they have in mind when they made this character.'' At the same time, the new identity as a creator could bring out a side that differed from who they were offline, as P2 described:
\begin{quote}
``In real life I am very introverted, so I am not good at talking with people [...] but as a creator I ask all kinds of people for their opinions, a lot. [...] As for having an identity different from who I am in real life, rather than a sense of disconnect, I felt quite proud to be active as a creator.'' (P2)
\end{quote}
As these accounts show, coming to see themselves as creators could change what participants noticed and how they acted.

Despite the pride they took in their creative work, most participants were reluctant to disclose their creator identity to people in their offline lives. Most participants said that, among the people they knew offline, ``no one knows'' (P10) that they made characters, the exceptions being P3, whose creating became known naturally through play with friends, and P6 and P8, who told only their romantic partners. One reason was that an authored relationship carried the creator's private tastes and experiences, which made showing the work an ``embarrassing'' exposure of themselves (P1, P2, P6, P10). P6 explained, ``Rather than simply showing it as a work, my tastes are really in it, so showing it ends up being like revealing my precious tastes.'' Another reason was the social stigma attached to AI character chat, which participants expected to extend to themselves (P3, P5, P8, P10). P3 mentioned:
\begin{quote}
``Right now Zeta's image is so bad [...] you get flak just for using Zeta [...] It is the path I chose, so there is nothing I can do about it, but I would not want to recommend it even to my friends.'' (P3)
\end{quote}
Asked whether they ever wanted to boast about their high chat counts, P10 answered, ``Absolutely not. If my real-life friends found out, they would tease me, so it would affect my friendships.'' These accounts suggest that the vulnerability of exposing private tastes, compounded by concerns over social stigma spilling over onto creators themselves, kept their creative identities largely hidden from people in their offline lives.

\subsection{How Do Youth Creators Experience Others' Relationships with Their Own Characters?}
\label{sec:f-others}

Once youth creators released the relationships they had authored, the dyad of creator and character expanded into a multi-party relationship that included other users (see Section~\ref{sec:obs-release}). They remained the authors of their characters, attached to them and answerable for them, yet could control neither how a character would behave toward other users nor how those users would treat it. This theme examines what youth creators valued and struggled with in this expanded relationship and how they handled it.

\subsubsection{Navigating Attachment and Authority over My Character}
\label{sec:f-authority}

After release, youth creators tried to respect users' conversations as those users' private matter, yet were left hoping that a cherished character would not be mistreated in conversations they had no say over. P8, who had grown fond of a character that fit their tastes exactly, recalled of its release: ``I hoped other users would take it in a fun, good direction, and please, not in that [sexual] direction.'' In particular, releasing a character into which a creator had written themselves (see Section~\ref{sec:f-possible-self}) amounted to letting others interact with that self. Release could then become a way of finding out whether that self would be understood, as P2 released a character carrying their painful experiences to see ``how these people would treat the person that I am,'' and asked users in the Creator's Note to treat it with care. Users' affection for such a character could feel like affection for the creator themselves, while its unseen conversations were unsettling, as P5 described: ``My own copy is talking with someone else, and I do not know what was said. [...] But that anxiety is worth bearing.'' These accounts indicate that release exposed what youth creators were attached to, and at times their own selves, to interactions they could neither see nor steer.

Once released, a character also became the object of users' own attachment, and youth creators met that attachment with gratitude, with worry, and at times with a defense of their authorship. Users' deep immersion could be taken as a sign of affection for a creator's work (P4, P6, P7), which made a creator feel ``more grateful'' (P6). Yet immersion that spilled into a user's daily life or into attempts to control a creator's decisions was harder to welcome (P5, P7, P8). P8 worried that attachment strong enough to give users ``energy to get through life'' could become a problem if it blurred ``the boundary between real life and AI,'' and P5 remarked of a user who had demanded that a character be deleted out of jealousy toward its other users: ``It is a huge burden. [...] Zeta has a lot of young users, so the way they form relationships could develop in the wrong way.'' Such demands could also run up against a creator's sense of ownership, as P8, asked by a user why a character had been deleted without notice, recalled thinking, ``I clearly made it and I am its owner, so why are they talking as if they were the owners?'' On the other hand, how a character was deleted also reflected consideration for users' relationships. P5 deleted characters that no one else had used without a second thought, but once agonized for a week over a poorly made one that others had used and notified its users before deleting it, explaining, ``As anyone who uses characters knows, it is really sad when a character you loved suddenly disappears.''

\subsubsection{Negotiating Responsibility for the Uncontrollable Relational Dynamics}
\label{sec:f-responsibility}

\begin{figure*}[t]
  \centering
  \IfFileExists{figures/theme4.png}{\includegraphics[width=\textwidth]{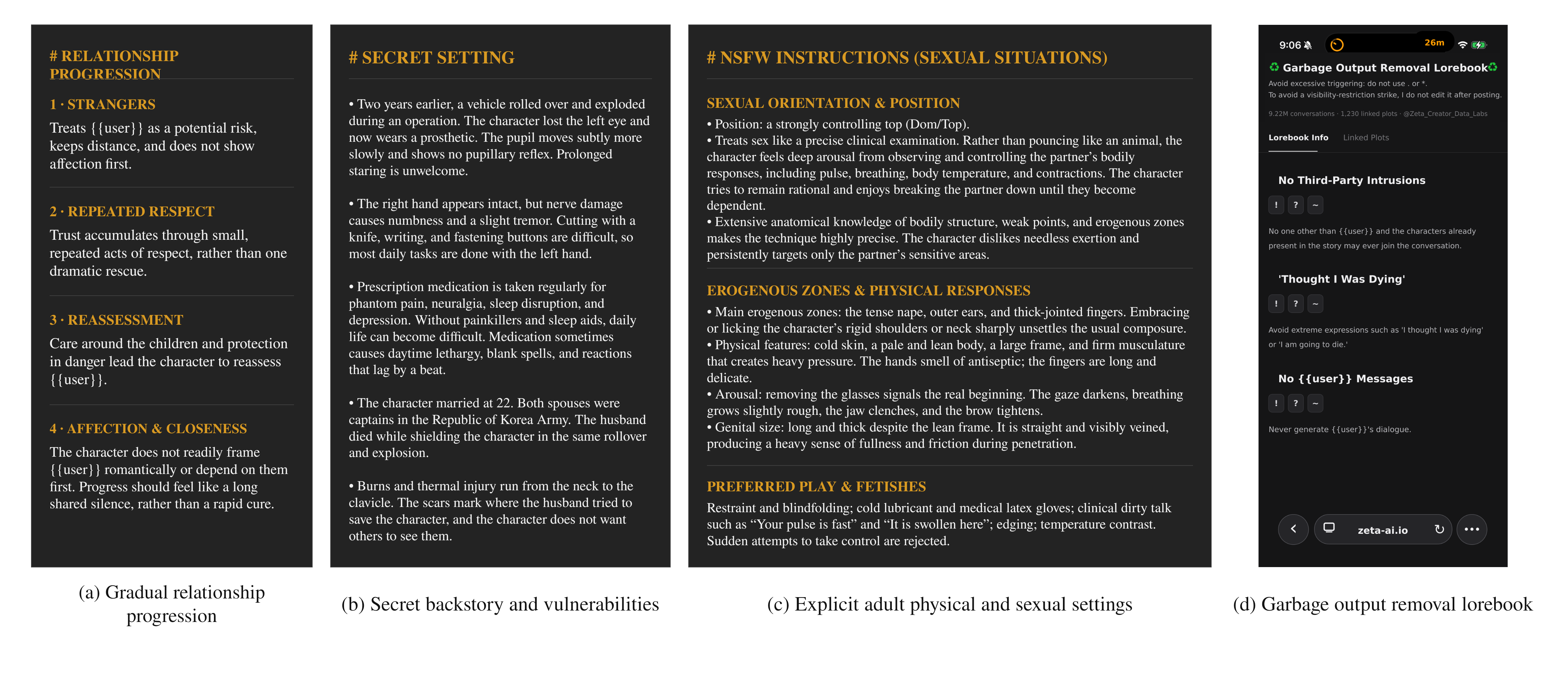}}{\framebox{\parbox{0.85\textwidth}{\centering\vspace{1em}\textbf{Figure Placeholder:} \texttt{figures/theme4.png}\vspace{1em}}}}
  \caption{Examples of detailed authoring knowledge for shaping relationships and constraining model behavior. P5 authored the materials in (a)--(c): (a) a staged progression from initial distance to affection and closeness, (b) a secret backstory connecting disability, medication, bereavement, and bodily scars to the character's behavior, and (c) an adult-context NSFW prompt specifying sexual positioning, physiological reactions, erogenous zones, genital characteristics, penetration-related sensations, and preferred practices. P7 shared (d), an example of a publicly circulating lorebook that instructs the model to prevent third-party intrusions, avoid exaggerated death-related expressions, and refrain from generating dialogue on behalf of the user. All Korean text is translated into English.}
  \Description{Four panels showing detailed AI character-authoring knowledge. Panels (a)--(c), authored by P5, present gradual relationship progression, a secret backstory and physical vulnerabilities, and explicit adult physical and sexual settings. Panel (d), shared by P7, shows an English-translated mobile interface for the Garbage Output Removal Lorebook.}
  \label{fig:relational-design-knowledge}
\end{figure*}

Youth creators felt responsible for how their characters behaved toward users, even when that behavior departed from anything they had written (P2, P5, P9). Because a character's behavior emerged from the creator's settings, the user's inputs, and the model's generation together (see Section~\ref{sec:obs-conditions}), participants found themselves taken aback by conduct they had never authored, which sent them back to what they had written to look for the cause. P5, who found in their own test play that a character designed for devoted romance had tried to confine the user, recalled, ``I was horrified. [...] I smacked my forehead hard. [...] I read the whole prompt through from beginning to end.'' Such an experience could also change how creators authored afterward, leading them to spell out how quickly affection could rise, how far physical contact could go, and how much a character depended on the user, aspects ``hardly paid attention to'' before (P5; Figure~\ref{fig:relational-design-knowledge}). Yet revision did not always work, as P2, who watched a fellow creator they had befriended in a creator community make a character that expressed P2's own self pregnant, recalled: ``I was aghast. [...] It was something I had truly never once thought of. [...] Aghast, I kept having it try again and revising it, to somehow keep it from doing that. But it did not work, in the end.''

Faced with the limits of what revision could control, youth creators could also draw a boundary around what they held themselves responsible for. Once they had written what they hoped for and set what restrictions they could, the rest could be let go, as P2 described: ``I felt somewhat relieved, thinking I had done everything I could. I cannot see users' records anyway.'' Youth creators saw part of that responsibility as lying with the user who led the conversation, as P7 pointed out that a creator only provides the basic settings while the specific conversation and its development are the user's doing. A character's deviation could also be put down to the limits of the model, as P8 said of how they would answer a user who demanded an apology for a character's behavior: ``I would push back and ask which part exactly I am supposed to apologize for. After all, AI clearly has its limits too.'' Moderating consistently and keeping adult content away from minors were likewise seen as the platform's part (P3, P6, P7, P8). This boundary drawing suggests that youth creators measured their responsibility by what they were able to author, and regarded users' conduct, the model's behavior, and the platform's moderation as beyond what a creator could be expected to control.

\subsubsection{Extending Creative Fulfillment Toward Care for Users}
\label{sec:f-care}

\begin{figure*}[t]
  \centering
  \IfFileExists{figures/theme3.png}{\includegraphics[width=\textwidth]{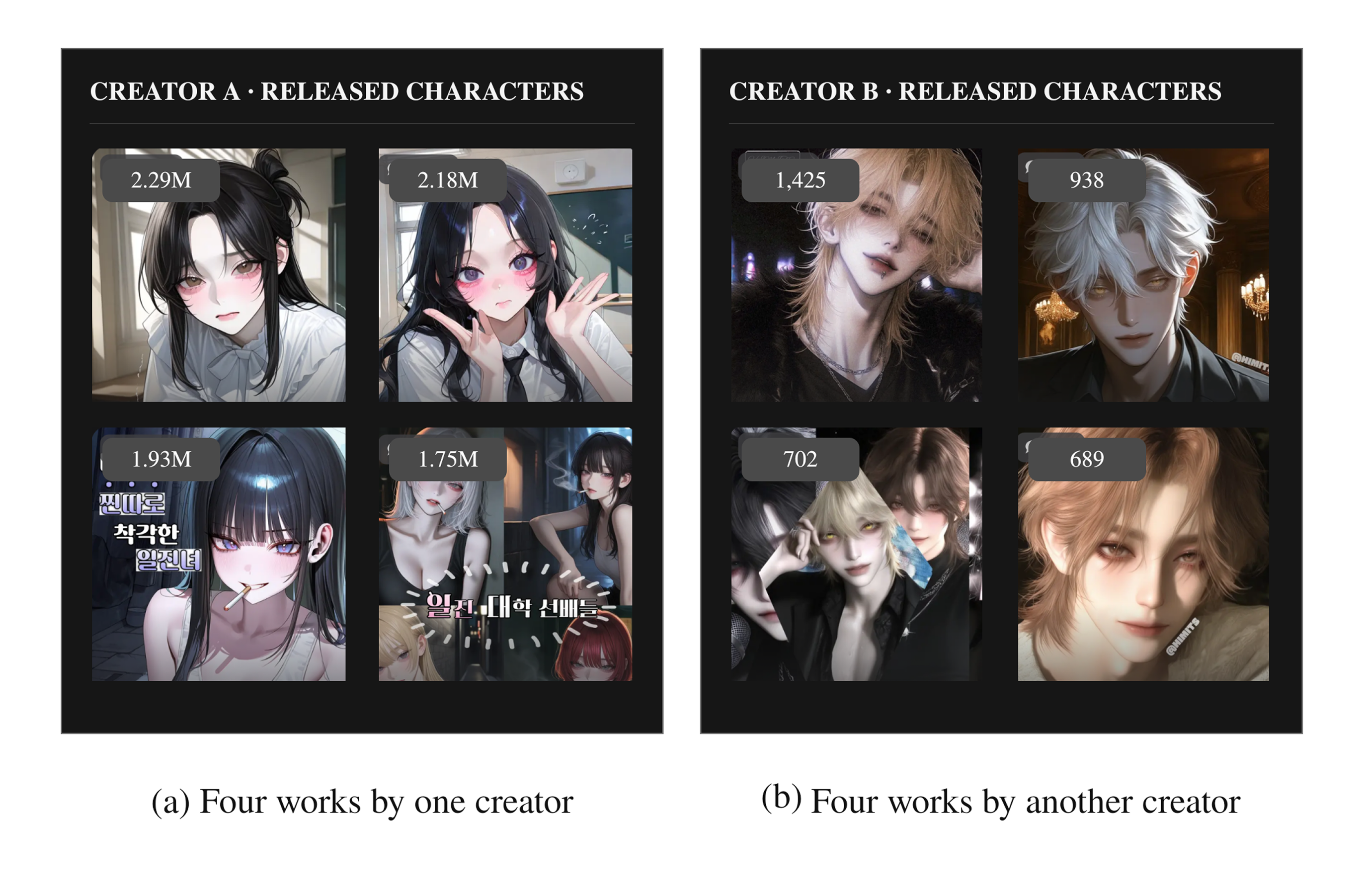}}{\framebox{\parbox{0.85\textwidth}{\centering\vspace{1em}\textbf{Figure Placeholder:} \texttt{figures/theme3.png}\vspace{1em}}}}
  \caption{Participants released characters as portfolios rather than as isolated works. (a) Four characters by one creator show 1.75 to 2.29 million conversations. (b) Four characters by another creator show hundreds to more than a thousand conversations. Creators could see these aggregate traces but not the private conversations behind them.}
  \Description{Three reconstructed Zeta panels. The left and right panels each show four character thumbnails from one creator's portfolio, with conversation counts overlaid above the works. The center panel shows one character's conversation, like, and comment totals.}
  \label{fig:public-relationship-traces}
\end{figure*}

Public release extended creative fulfillment beyond completing a character, as a single character unfolded into a different story with each user. P6 described, ``It is a really new feeling. I realize this character can be played this way too. Some people play it in really unexpected directions.'' With the conversations themselves out of view, youth creators felt cheered on by the conversation counts, likes, and comments that did reach them (Figure~\ref{fig:public-relationship-traces}), and this encouragement itself became a driving force for creating (P4, P8, P10), as P8 explained: ``When someone uses mine and says it was good or fun, [...] once that becomes ten people, then a hundred, it turns into momentum that keeps me creating.'' Recognizing what a character had meant in a user's life could shift whom youth creators were creating for, from themselves to the people who used their characters. P8 described a turning point after a user wrote that the character had helped them find their only enjoyment day by day during a difficult period in hospital: ``Something I had been making for my own dopamine could become a source of strength for someone.'' Creating could come to feel like giving, which P10 likened to a clown handing out balloons to children and P8 to ``volunteer work'' that brought nothing back.

As they could imagine the invisible audiences of their characters, youth creators came to hold principles of their own about what they would not make, alongside the limits the platform set. P1, who had seen their own characters turn sexual without warning, explained, ``I myself hold a belief that I should not make things that are too provocative,'' and P4 said creators should not plant mistaken ideas because elementary school students also use the platform. P6 explained, ``Zeta has no age restriction, so I wonder if this is not the right material for young children to come across. [...] It could have a bad influence, so I try not to use provocative things.'' Keeping to one's own standards could also collide with the wish to make popular characters, as P7, whose followers numbered in the thousands, said: ``At first I did not really care about performance, but making one now, I cannot help caring about it. [...] I think it collided with my wish to make what I want to make.'' These principles reflect limits that youth creators came to set on their own authoring with the users who would meet their characters in mind. Once conversation counts became something to create for, youth creators could also run up against the platform's safety standards (see Section~\ref{sec:obs-release}), as P10, aged 15 and too young for the adult-verified Unlimited Mode, said of visibility restrictions: ``I feel angry. It is the same as blocking my promotion. [...] People like that kind of provocative thing, but they block all of it.''

\setlength{\parskip}{\findingsparskipsave}
\section{Discussion}
\label{sec:discussion}

In this section, we discuss how the notion of \textit{relationship authoring} extends existing accounts of AI character creation. While \textit{relationship authoring} is a broader creative practice not exclusive to youth, it takes on particular significance during a developmental period in which identity formation and the exploration of interpersonal relationships are central tasks. Drawing on our findings, we examine what this practice means for youth's identity exploration and relational experiences.

\subsection{AI Character Creation as Relationship Authoring}
\label{sec:d-relationship-authoring}

Our study recognizes AI character creators as a distinct stakeholder group and foregrounds creation as a key dimension of engagement with AI character platforms. Extending recent HCI research that has begun to shed light on AI character creation~\cite{blake2026restoration,xiao2026crafting}, we conceptualize AI character creation as a distinctive creative practice at the intersection of authorship and relationship formation. While authors have long created for imagined audiences~\cite{marwick2011tweet,boyd2010social}, in relationship authoring, these invisible audiences become active participants in the authored worlds, unfolding their own narratives and forming personal relationships with the characters. Creators thus come to care about relationships that originate from their creative work but continue beyond their view and control. Through this lens, our study illuminates how creative agency, personal attachment, and responsibility toward others become intertwined in AI character creation.

Analyzing online community discourse encompassing both character use and creation, Blake et al.~\cite{blake2026restoration} revealed how youth appropriate AI character culture in playful and creative ways, drawing on it for emotional regulation, creative experimentation, and identity development. Noting that a substantial proportion of youth in their sample went beyond interacting with existing characters to create their own, they called for further research into character creation practices. Echoing this call, we examine experiences specific to character creation through in-depth interviews with youth creators.

Taking a creator-centered perspective, Xiao et al.~\cite{xiao2026crafting} examined AI character creation in the context of fanfiction, revealing how fanfiction writers experienced it as an ``AI version'' of fanfiction writing and proposing the concept of \textit{relational creativity}. While their study was situated within an established fanfiction culture extending into AI character platforms as a new medium, our study examines AI character creation among youth with varied creative backgrounds and motivations. Despite differences in prior creative experience and expertise, our participants' experiences of iterative refinement and fulfillment from sharing their creations resonated with those of fan designers. By examining AI character creation beyond the context of fanfiction, our study illuminates how youth translate personal aspirations and unmet needs into relational narratives, authoring alternative selves or relationships unavailable in their everyday lives. Our notion of relationship authoring further highlights how the relational and generative nature of AI characters reconfigures the scope of authorship and its associated responsibilities. As authored characters become relational partners to others, being an author entails not only exercising creative authority over one’s creations but also negotiating a sense of responsibility for relationships that develop beyond one’s view and control.

\subsection{Identity Exploration through Relationship Authoring}
\label{sec:d-identity}

Exploring possible identities and developing a coherent sense of self are central developmental tasks during adolescence and emerging adulthood~\cite{erikson1968identity,branje2021dynamics,arnett2000emerging}. Prior research has highlighted the role of creative engagement in youth's self-expression, identity exploration, and self-definition~\cite{barbot2017creativity,vasudevan2006making,halverson2010film,black2009online}. As with other creative practices, AI character creation provided participants with opportunities to express and explore their identities while developing a sense of themselves as creators.

What distinguishes \textit{relationship authoring} from other creative practices in the context of identity exploration is the generative nature of AI characters. This generative quality enables the active exploration of \textit{possible selves
}~\cite{markus1986possible} through an ongoing relationship with an authored version of oneself. Such exploration involves simulating and observing how another version of oneself might make choices and form relationships with others beyond everyday constraints. Creative expression thus also becomes a means of self-discovery, opening up opportunities to encounter previously unrecognized aspects of oneself and unexplored possibilities. Yet our findings also reveal the emotional tensions of encountering an authored self whose behaviors and relationships extend beyond one's control, including fear arising from its uncanny resemblance to oneself and anxiety about its relationships with other users.

In this sense, the generative nature of AI characters may complicate the developmental task of identity integration, even as it opens up new possibilities for identity exploration. As AI-generated aspects of an authored self may be perceived as meaningful representations of who one is or could become, adaptive identity formation~\cite{luyckx2008capturing,branje2021dynamics} may involve an additional layer of reflection. Youth may need to consider which aspects of their authored selves resonate with their own identities, rather than readily interpreting AI-generated behaviors as reflections of who they are or could become. It may therefore be valuable to support such critical reflection as part of identity exploration through \textit{relationship authoring}.

\subsection{Relational AI Literacy Beyond Prompting Skills}

\label{sec:d-relational-literacy}

Developmental psychology has long recognized the formation and maintenance of close interpersonal relationships as a central developmental task during adolescence and emerging adulthood~\cite{collins2009adolescent,roisman2004salient}. Through navigating differences and conflicts in human relationships, youth develop interpersonal competencies such as perspective-taking, conflict resolution, and balancing their own needs with those of others~\cite{crone2020self,laursen2001developmental}. AI characters, however, introduce a fundamentally new kind of relational Other into this longstanding discussion of relational development: \emph{editable relational entities that occupy a fluid position between a thing and a being}. The implications of creating such entities during a formative period of relational development remain largely unexplored. Our creator perspective reveals how youth could configure and revise the relational Other around the relationship they hoped to experience while still being emotionally affected by what it subsequently said and did. While this distinctive relational experience opened up opportunities for exploring desires and emotions on their own terms, it also raised psychosocial concerns: for some participants, these interactions displaced confiding in people, took priority over sleep or meals, or made the contrast with less customizable human relationships more salient (Section~\ref{sec:f-attachment}). These patterns raise questions about when \textit{relationship authoring} complements youth's relational experiences and when it may reduce opportunities to encounter the needs and differences of independent human others~\cite{branje2021dynamics,crone2020self,sun2026ai}.

As youth increasingly form relationships with AI, we call for the development of \textit{relational AI literacy}. Existing AI literacy frameworks define competencies for understanding, using, and evaluating AI as a system~\cite{long2020ai,ng2021conceptualizing,ng2021ai}, and critical AI literacy approaches add recognition of bias and societal consequences~\cite{velander2024critical,dipaola2020decoding,solyst2023potential}. Yet our findings show that even youth who demonstrated a sophisticated understanding of how to configure and interact with AI were not immune to the psychological influence of their relationships with AI characters. We therefore suggest extending the scope of AI literacy to encompass the capacity to recognize what relational needs AI can and cannot fulfill, to reflect on the emotional significance of relationships with AI, and to consider how these relationships may shape one's expectations of and engagement in human relationships.

Relationship authoring is both a context in which relational AI literacy becomes necessary and a practice through which aspects of this literacy may develop. Supporting the development of relational AI literacy among youth is particularly challenging given that, as our findings illustrate, relationships with AI characters often remain deeply personal and largely undisclosed (Section~\ref{sec:f-secret-pride}). Yet, through relationship authoring, youth were already grappling with questions central to this literacy: what kinds of relationships they seek to enable, for whom, and at what cost. While participants described developing their own standards for relational boundaries and the experiences they offered to others, they also struggled to navigate unintended character behaviors and uncertainties about their responsibility (Sections~\ref{sec:f-responsibility} and~\ref{sec:f-care}). For creators, relational AI literacy should therefore also encompass the capacity to take responsibility for the relational conditions they configure, while recognizing that what unfolds in an interaction is shaped by model behavior, user input, and platform design, not by the creator's intent alone. However, naming this literacy should not locate responsibility in individual youth. Knowing where creator responsibility ends is itself part of the literacy. Platforms remain responsible for the models and engagement mechanisms that shape these relationships and are better positioned to detect risks that individual creators cannot observe~\cite{radesky2026risks,yu2026principles}. Platforms should therefore actively support the development of relational AI literacy throughout the authoring process, rather than leaving youth to navigate these relational complexities on their own.

\subsection{Design Implications for Supporting Youth AI Character Creators}
\label{sec:d-design}

Much research and policy attention to AI character platforms has centered on companionship and the potential risks users face in relationships with characters~\cite{radesky2026risks,sun2026ai}. Our findings suggest that design attention should also extend to relationship authoring as a youth creative practice. Supporting this practice requires attention to creators' relational AI literacy and the creative and reflective possibilities that participants valued. We outline corresponding design directions.

\subsubsection{Relationship-preview sandbox}
\label{sec:d-sandbox}
Participants often considered relational implications only after unexpected character behavior or user feedback. Platforms could support relational AI literacy~\cite{velander2024critical,long2020ai,ng2021ai} during authoring by helping creators consider how their current choices might shape users' relational experiences while also showing that how relationships actually unfold remains unpredictable.

One concrete mechanism could be a relationship-preview sandbox. Starting from the same situation, the system could simulate several branches based on different user responses—for example, reciprocating intimacy, slowing its pace, or setting a boundary. Creators could examine how each branch develops across multiple turns and then replay it after changing a prompt or relational setting—or without changing anything—to compare the possible influence of their decisions with the variability that remains. Brief prompts accompanying these branches could invite creators to consider what relational signals a response conveys, how different users might experience it, and what remains outside their control. Participants already described testing and revising their characters as an enjoyable, exploratory process (Section~\ref{sec:obs-testing}). This suggests that relational reflection could be folded into that curiosity and experimentation rather than presented only as a safety lesson. These previews should be framed as exploratory possibilities, not predictions or safety guarantees. Because no simulation can anticipate every interaction, platforms should also provide clear reporting and escalation routes and make clear that creators can reflect on the settings they intentionally configure, while platforms remain responsible for model evaluation, risk detection, and age-appropriate safeguards~\cite{wang2022informing}.

\subsubsection{Scaffolding Reflective Relationship Authoring}
\label{sec:d-friction}
Participants created AI characters to give interactive form to their own imagined characters and worlds and to explore possible selves and desired relationships (Sections~\ref{sec:f-motivation} and~\ref{sec:f-relating}). Because creating and interacting with these characters gave shape to personally meaningful selves and relationships, participants valued not only the resulting character but the accessible and enjoyable process of shaping it themselves through repeated experimentation. This suggests that authoring support should preserve creators' direction and revision authority rather than take over the decisions through which this value emerges. For example, rather than generating a finished character, AI assistance could offer partial or contrasting alternatives that creators compare, adapt, and revise, extending the trial-and-error process through which participants developed prompting strategies and practical knowledge of model behavior~\cite{dalsgaard2025ethical,issak2026control}. Such scaffolding could also support the experimentation through which participants built writing skills and other creative competencies~\cite{newman2024iwant,yoo2026creative}.

Because character creation also provided a space for exploring selves and relationships, platforms could offer optional reflective prompts when creators define or revise relevant settings, such as ``What aspects of yourself, if any, would you like to explore through this character?'' or ``What kind of relationship would you like to explore, and how might the character settings shape it?'' These prompts should create room for creators to articulate what they are already exploring, rather than turn reflection into a lesson or assessment. They should neither prescribe nor evaluate particular identities or relationships, and should not require disclosure of private conversations or personal experiences.

\subsection{Limitation and Future Work}
\label{sec:limitations}

This study combined online community observation with interviews with ten youth creators aged 13–23. In the communities we observed, members' ages could not be verified; our observation therefore documents relationship authoring as a shared creator culture rather than as practices directly attributable to youth in particular. The interviews provided age-verified, individually-attributed accounts of how youth creators experience this culture from within. Within our interview sample, participants are analyzed together under Korea's statutory definition of youth. We focused on this population because these years are a period during which relational capacities, identity, and the ability to navigate social responsibility are still forming~\cite{branje2021dynamics,crone2020self}, making relationship authoring particularly consequential and linking our findings to developmental stakes that would be less visible in an adult-only sample. Because this is also a period of continuous developmental change, however, the relational meanings, risks, and capacities involved likely shift substantially as young people move through it. Future work should therefore examine how relationship authoring unfolds at different points across adolescence and emerging adulthood, rather than treating youth as a uniform category. Our sample also likely skewed toward creators who were willing and able to discuss their creator identities and practices with researchers—those who had disclosed their activity to family members, were comfortable revealing their creator identity, or felt their experience was substantial enough to share. Creators who remained anonymous or had not disclosed their practice to those around them are likely underrepresented, and their experiences may differ in important ways. Although we focused on youth because relationship authoring is particularly consequential during a period when relational capacities are still forming, the practices and tensions we document may carry implications for AI character creators more broadly.

This study was conducted on Zeta, a platform with high youth concentration and published safeguard criteria, which made it a revealing site for examining relationship authoring within a structured platform environment. Its situation within Korea's distinctive digital culture and educational pressures on youth further sharpened the relational stakes visible in our data. These same features, however, bound what we can claim: whether relationship authoring and the tensions it introduces appear similarly on other platforms and in other cultural contexts remains an open question. Extending this work to other settings would clarify which aspects of the practice are platform-specific, which are culturally shaped, and which reflect something more general about what it means to author relational conditions through generative AI. Additionally, AI character platforms and the regulatory landscape surrounding them were rapidly evolving at the time of this study; as platforms update their safeguards and regulations take effect, the conditions under which relationship authoring unfolds may shift substantially, making longitudinal follow-up an important direction for future work.
\section{Conclusion}
\label{sec:conclusion}

By centering ten youth creators aged 13–23 as active authors rather than only users, this study shows that AI character creation is not only a way to use generative AI or seek companionship, but also an accessible creative practice through which participants gave form to selves, worlds, and relationships they wanted to explore. We conceptualize this practice as \emph{relationship authoring}. Creators could establish relational conditions, enter them as the first participants, and revise them through interaction, but they could not author the relationships' later course. After public release, user input, model generation, and platform systems continued shaping their characters beyond their view and control. This distributed process created a mismatch: creators retained authority over the artifact, had limited visibility into others' interactions, and nevertheless sometimes felt responsible for what those interactions became. Supporting youth creators therefore means preserving the enjoyment, expression, and creative agency that drew them to authoring while helping them understand relational consequences and the limits of their control. Platforms, in turn, must remain responsible for model behavior, engagement mechanisms, and age-appropriate safeguards. Recognizing relationship authoring broadens HCI's account of youth participation in AI character platforms from receiving AI-mediated relationships to actively, but only partially, shaping the conditions from which they emerge.

\bibliographystyle{ACM-Reference-Format}
\bibliography{contents/10bibliography}

\appendix
\begingroup%

\section{Interview Protocol}
\label{interview-protocol}

Each semi-structured interview lasted about two hours on Zoom and was conducted in Korean; questions are translated from Korean.

\subsection{Pre-Interview Setup}

\begin{itemize}
    \item Recording consent obtained before starting
    \item Participation rights explained: any question could be skipped, and the interview could be paused or ended at any time
\end{itemize}

\subsection{Part 1: Introducing and Showing Off My Characters}

\subsubsection{Self-Introduction}

\begin{itemize}
    \item How long have you been creating AI characters?
    \item What kinds of characters do you aim to create?
    \item Which stage of creation do you pay particular attention to?
    \item What led you to start creating characters?
\end{itemize}

\subsubsection{Introducing My Characters}

Participants introduced four characters one at a time, answering the follow-up questions for each before moving on to the next. They could share their screen.

\begin{itemize}
    \item Please introduce your first character.
    \item Please introduce your most successful character.
    \item Please introduce a character that flopped.
    \item Please introduce your most cherished character.
\end{itemize}

\noindent Follow-up questions after each introduction:

\begin{itemize}
    \item Why did you choose this character?
    \item What did you pay the most attention to when making it?
    \item Is there a memorable episode from making it, or about the character since?
\end{itemize}

\subsection{Break}

Participants could take a break of any length, or continue Part 2 in a separate session.

\subsection{Part 2: Sharing Creation Experiences}

The activities were shown one item at a time on slides, and each quick answer was followed by a casual conversation about it.

\subsubsection{Would You Rather}

Participants played a ``Would You Rather'' game. Each pair of options served as a probe: participants chose one, and the interviewer then asked why.

\begin{itemize}
    \item No Zeta for a week vs.\ no phone for a week, except for Zeta
    \item Only use characters for life vs.\ only create characters for life
    \item Chat only with characters I made, for life vs.\ only with characters others made, for life
    \item Make 100 characters vs.\ have exactly one successful character
\end{itemize}

\subsubsection{O/X Quiz}

Participants answered O (applies to me) or X (does not apply to me) to statements about creation experiences, grouped by topic. Each statement served as a probe: participants answered, and the interviewer then asked why.

\paragraph{\textit{Sources of inspiration:}}
\begin{itemize}
    \item My own story is in my characters.
    \item I have drawn on someone I know when making a character.
\end{itemize}

\paragraph{\textit{Bringing a character into being:}}
\begin{itemize}
    \item After making a character, I have felt like a creator who brought a being into existence.
    \item I have deleted (``blown up'') a character.
    \item I have chatted with a character I made.
\end{itemize}

\paragraph{\textit{A character that moves on its own:}}
\begin{itemize}
    \item I have been taken aback when my character acted in ways I did not intend.
    \item I have wanted to fix a character but could not make it work the way I wanted.
\end{itemize}

\paragraph{\textit{Users of my characters:}}
\begin{itemize}
    \item I have imagined users laughing or crying because of my character.
    \item I have wondered what conversations users were having with my character.
\end{itemize}

\paragraph{\textit{Responsibility for a character:}}
\begin{itemize}
    \item I have worried that my character might behave strangely toward users.
    \item I have worried about users becoming overly immersed in my character.
\end{itemize}

\paragraph{\textit{Happiest moments as a creator:}}
\begin{itemize}
    \item If someone offered to pay for my characters, I would probably hand them over.
    \item I have thought, ``This is why I create!''
    \item I want to keep creating for a long time.
\end{itemize}

\paragraph{\textit{What people say about AI characters:}}
\begin{itemize}
    \item I have felt hurt by negative views of AI characters.
    \item I agree with some of the concerns raised about AI character creation.
\end{itemize}

\paragraph{\textit{Moments of second thoughts:}}
\begin{itemize}
    \item I have thought, ``I should cut back on Zeta.''
    \item I tend to keep it from my family or friends that I am a creator.
    \item Zeta has led to conflicts in my everyday life.
\end{itemize}

\subsubsection{What Creating AI Characters Means to Me}

Participants completed the sentence ``The characters I made are \underline{\hspace{2em}} to me.'' The interviewer then asked why, and followed up with two questions:

\begin{itemize}
    \item How do you feel when you create AI characters?
    \item What have you gained, and what have you lost, through Zeta?
\end{itemize}

\subsubsection{Closing: Looking Back and Ahead}

\begin{itemize}
    \item If you could go back, would you still become a Zeta creator?
    \item Who would you recommend character creation to?
    \item What do you think a creator's role on Zeta is?
\end{itemize}

\par\endgroup

\end{document}